\pdfoutput=1
\documentclass[10pt,a4paper,twocolumn]{article}
\usepackage[T1]{fontenc}
\usepackage{amsmath}
\usepackage{amsthm}
\usepackage{newtxtext}
\usepackage{newtxmath}
\usepackage[a4paper,left=18mm,right=18mm,top=22mm,bottom=26mm,columnsep=6.5mm]{geometry}
\usepackage{microtype}
\usepackage{graphicx}
\usepackage[shortlabels]{enumitem}
\usepackage{xcolor}
\usepackage{caption}
\usepackage[natbibapa]{apacite}
\usepackage[colorlinks=true,linkcolor={blue!45!black},citecolor={blue!45!black},urlcolor={blue!45!black},
  hypertexnames=false,pdfusetitle]{hyperref}

\setlist[enumerate]{leftmargin=*,topsep=2pt,itemsep=1pt,parsep=0pt}
\makeatletter\def\NAT@sort{\z@}\makeatother

\theoremstyle{plain}
\newtheorem{theorem}{Theorem}
\newtheorem{proposition}{Proposition}
\newtheorem{corollary}{Corollary}

\providecommand{\Prob}{\operatorname{P}}

\newcommand{\Pois}{\operatorname{Poisson}}

\newcommand{\wM}{w_{M}}
\newcommand{\thM}{\theta_{M}}
\newcommand{\thS}{\theta_{S}}
\newcommand{\NM}{N_{M}}
\newcommand{\NS}{N_{S}}
\newcommand{\Q}[3]{Q_{#1}\!\left(#2,\,#3\right)}
\newcommand{\psip}{\psi_{p}}
\newcommand{\uG}{u}
\newcommand{\FU}{F_{U}}
\newcommand{\FF}{\textsf{FF}}
\newsavebox{\figbox}

\hypersetup{pdftitle={The Fay–Feuer gamma interval for weighted sums of Poisson counts is not always conservative},pdfauthor={Yuta Nonomiya}}

\begin{document}

\twocolumn[{%
\begin{center}
{\LARGE\bfseries The Fay--Feuer gamma interval for weighted sums of Poisson counts is not always conservative\par}
\vspace{10pt}
{\large Yuta Nonomiya\textsuperscript{1,2}\par}
\vspace{6pt}
{\small
\textsuperscript{1}Graduate School of Informatics, Osaka Metropolitan University, Sakai, Japan\\
\textsuperscript{2}German Research Center for Artificial Intelligence GmbH (DFKI), Kaiserslautern, Germany\\[3pt]
Correspondence: Yuta Nonomiya (\href{mailto:nonomiya.yuta@omu.ac.jp}{nonomiya.yuta@omu.ac.jp})\par}
\end{center}
\vspace{4pt}
\begin{center}
\begin{minipage}{0.9\textwidth}
\small\noindent\textbf{Abstract.}\enspace The Fay--Feuer gamma interval for weighted sums of independent Poisson counts has long been recommended
for its hypothesized conservativeness. We disprove this hypothesis by constructing an analytic finite
counterexample to two-sided conservativeness at the 95\% confidence level. At a weight ratio of 100:1,
computer-assisted proofs also establish upper-limit undercoverage for the 95\% interval and two-sided
undercoverage for the 99\% interval. Motivated by a common feature of these counterexamples, we study a joint
limit in which the small-weight contribution has diverging mean and vanishing variance. This limit reveals a
sawtooth structure in the upper noncoverage probability. We show that the first peak dominates all
subsequent peaks for every confidence level of at least 90\%, yielding a closed-form expression for the
limiting worst-case upper noncoverage probability. At the 95\% level, this probability is 5.18\%, so that upper-limit noncoverage
alone suffices to violate two-sided conservativeness. Accounting also for lower-limit noncoverage, we show
that limiting two-sided coverage approaches 94.47\% near the first peak. The failure arises because the gamma
approximation loses the skewness correction retained by the exact Poisson upper limit.\par
\vspace{6pt}
\par
\end{minipage}
\end{center}
\vspace{14pt}
}]

\section{Introduction}\label{sec:intro}

Many estimates are weighted sums $y=\sum_iw_ix_i$ of independent Poisson counts $x_i$ with known
positive weights $w_i$. A directly standardized rate is the classical example: with person-years $n_i$
and standard proportion $s_i$ in stratum $i$, the weights are $w_i=s_i/n_i$. The same structure arises in
prevalence estimates from weighted surveys \citep{bayer2023confidence} and in event rates estimated by
importance sampling, where the weights are inverse sampling probabilities
\citep{terres2023behavioral,chen2026confidence}.

Unless all weights are equal, the distribution of $y$ is not determined by its mean alone, which
complicates the construction of confidence intervals. For inference on the mean of $y$,
\citet{fay1997confidence} approximate its distribution by a gamma distribution with the same mean and
variance. For the upper limit, they increase the mean by $k$ and the variance by $k^2$, corresponding
to one additional event of weight $k$. With unequal weights, they note that ``it is unclear what value
of $k$ to use.'' They then hypothesize that a conservative confidence limit can be obtained by taking
$k$ to be the maximum possible discrete increase in $y$, that is, the largest weight
\citep[p.~795]{fay1997confidence}, and support the hypothesis with a simulation study
\citep[pp.~795--800]{fay1997confidence}. With equal weights, the interval reduces to the exact Poisson
interval of \citet{garwood1936fiducial}, whose limits each have one-sided coverage of at least
$1-\alpha/2$.

The interval, which we denote \FF, has since been recommended when guaranteed coverage is needed.
\citet[p.~386]{fay2017confidence} wrote ``If guaranteed coverage is needed, the gamma confidence
interval of Fay and Feuer (1997) (i.e., G1) is recommended,'' and \citet[p.~1]{talih2022evaluation}
wrote that ``the Fay--Feuer gamma method remains the gold standard.'' The limits depend on the data only
through $y$, $v=\sum_iw_i^2x_i$ and the largest weight and are quantiles of gamma distributions, which
makes \FF\ easy to calculate \citep[pp.~791, 800]{fay1997confidence}. The data presentation standards of
the National Center for Health Statistics use \FF\ for age-adjusted vital rates
\citep{parker2023national}, and \FF\ has also been adapted to survey-weighted prevalence
\citep{bayer2023confidence}.

Despite its widespread use and empirical support, the conservativeness of \FF\ remains an unproven
hypothesis, as several authors have acknowledged
\citep{talih2022evaluation,terres2023behavioral,chen2026confidence}.

We show that the hypothesis is false and characterize the failure mathematically. We give explicit
finite counterexamples to one-sided and two-sided conservativeness and quantify the undercoverage in a
joint limit. The failure can arise when cells with small weights contribute substantially to the mean
but little to the variance, causing the gamma approximation to lose the skewness correction retained by the exact
Poisson upper limit. The underlying difficulty is that moment matching within the two-parameter gamma
family is not equivariant under translation. A nearly deterministic additive component can therefore alter
the shape of the approximating distribution while leaving the underlying random variation essentially
unchanged.

\section{The interval and finite counterexamples}\label{sec:counterexample}

Let $x_1,\dots,x_n$ be independent Poisson random variables with means $\theta_i\ge0$ and known
positive weights $w_i$. Write $\wM=\max_iw_i$ and define
\begin{equation}\label{eq:yvmu}
y=\sum_i w_ix_i,\qquad v=\sum_i w_i^2x_i,\qquad \mu=\sum_i w_i\theta_i .
\end{equation}
We seek a confidence interval for $\mu$; $y$ and $v$ are unbiased estimators of $\mu$ and
of the variance of $y$.

For a two-sided confidence level $1-\alpha$, with $\alpha\in(0,1)$, let $p=1-\alpha/2$ and
$z=\Phi^{-1}(p)$, where $\Phi$ and $\phi$ are the standard normal distribution function and density. Let $\Q{q}{m}{s^2}$ denote
the $q$-quantile of the gamma distribution with mean $m$ and variance $s^2$. The \FF\ interval is
$[L,U]$, where
\begin{equation}\label{eq:ff}
L=\Q{\alpha/2}{y}{v},\qquad U=\Q{p}{y+\wM}{v+\wM^2},
\end{equation}
with $L=0$ if $y=0$. The maximum weight is taken over all cells, including those with zero counts. If
all weights equal $w$, then $U=w\,\uG(X)$, where $X=\sum_ix_i$ and $\uG(j)=\Q{p}{j+1}{j+1}$ $(j\ge0)$ is
the exact Poisson upper limit of \citet{garwood1936fiducial}. We write $u_0=\uG(0)=-\log(\alpha/2)$.
With the standardized gamma quantile $\psip(a)=\{\Q{p}{a}{a}-a\}/\sqrt a$, the scaling property of the
gamma distribution gives $\Q{p}{m}{s^2}=m+s\,\psip(m^2/s^2)$ for $m,s>0$ (Lemma~S1).

Each limit can also be used separately as a one-sided confidence limit with nominal coverage
$p=1-\alpha/2$. We focus on the upper noncoverage probability $\Prob(U<\mu)$, hereafter called the
\emph{upper error}, and its ratio to the nominal value $\alpha/2$. A ratio greater than one indicates
undercoverage of the upper limit. Since $\{L\le\mu\le U\}\subseteq\{\mu\le U\}$, the two-sided coverage
probability is at most $1-\Prob(U<\mu)$.

Multiplying all weights by a common positive constant $a$ transforms $(y,v,\mu)$ into
$(ay,a^2v,a\mu)$ and, by the scaling property of the gamma distribution, $(L,U)$ into $(aL,aU)$. Both
one-sided and two-sided coverage probabilities are therefore invariant under this transformation, and we
may set $\wM=1$ without loss of generality. Most of our analysis concerns the two-weight
family $Y=r\NS+\NM$, where $\NS\sim\Pois(\thS)$ and $\NM\sim\Pois(\thM)$, the counts of the cells with the small weight $r$ and the largest weight~1, are independent and $0<r\le1$. We write
\begin{equation}\label{eq:twoweight}
c=r\thS,\qquad \tau^2=rc,\qquad \mu=c+\thM ,
\end{equation}
where $c$ and $\tau^2$ are the mean and the variance of the contribution $r\NS$.

Our computer-assisted proofs combine analytic bounds with finite computations in ball arithmetic using
Arb \citep{johansson2017arb} (Section~S5). All other proofs are analytic.

\begin{proposition}\label{prop:counter}
Let $Y=r\NS+\NM$.
\begin{enumerate}[(i)]
\item If $r=10^{-12}$, $\thS=10^{16}$, $\thM=2.98$ and $\alpha=0.05$, then
$\Prob(U<\mu)>0.0507$. Hence the one-sided coverage of the Fay--Feuer upper limit is below
$0.9493<0.975$, and the two-sided coverage of the Fay--Feuer interval is below $0.95$.
\item If $r=0.01$, $\thS=300$, $\alpha=0.05$ and $\thM=3.45$, then $\Prob(U<\mu)>0.02893>0.025$, so that the
one-sided coverage of the Fay--Feuer upper limit is below $0.975$.
\item If $r=0.01$, $\thS=300$, $\alpha=0.01$ and $\thM=4.35$, then $\Prob(U<\mu)>0.01224>0.01$, so that the
two-sided coverage of the Fay--Feuer interval is below $0.99$.
\end{enumerate}
Part (i) has an analytic proof; parts (ii) and (iii) have computer-assisted proofs.
\end{proposition}

In (i), $c=10^4$ and $\tau^2=10^{-8}$, suggesting $U\approx c+1+1.96<c+2.98=\mu$ when $\NM=0$. By Chebyshev's inequality, $|r\NS-c|\le0.005$ with probability at
least $1-10^{-8}/0.005^2=0.9996$. On the intersection of this event with $\{\NM=0\}$, the upper gamma distribution has shape
above $10^8$ and $\mu$ exceeds its mean by at least 1.974 standard deviations, so that by a
Berry--Esseen bound for the gamma distribution \citep[Theorem~1]{korolev2012improvement} its probability below $\mu$ exceeds 0.975 and $U<\mu$. By
independence, $\Prob(U<\mu)\ge0.9996\,e^{-2.98}>0.0507$, and the two-sided error is at least the upper
error. The extreme weight ratio allows a direct analytic proof using elementary numerical bounds (Section~S2).

In (ii) and (iii), $c=3$ and $\tau^2=0.03$. For every lattice point $(\NS,\NM)$ of a finite window, the event $U<\mu$ is decided
by a rigorous bound on a single gamma probability, and the Poisson probabilities of the points with
$U<\mu$ are summed with rigorous lower bounds (Section~S5). In both cases, every point of the window at
which $U<\mu$ has $\NM=0$.

The configurations share a common structure: the small-weight contribution is concentrated around its
mean $c$, with a small variance $\tau^2=rc$, so that $Y$
is nearly the Poisson count of the cell with the larger weight shifted by a constant; this cell has an expected
count $\thM$ of 2.98 to 4.35. When $\NM=0$, $U<\mu$ if and only if $U-y<\thM-(r\NS-c)$, where $r\NS-c$ is close to zero. The excess
$U-y$ can then fall below the exact Poisson upper limit after zero events, $u_0=-\log(\alpha/2)$, which
equals 3.689 at the 95\% level, so that, up to this small deviation, every $\thM$ between the excess and
$u_0$ gives an upper limit below $\mu$. These counterexamples motivate the joint limit $c\to\infty$ and $\tau^2=rc\to0$.

\section{Limiting coverage}\label{sec:asymptotic}

\begin{figure*}[t]
\sbox{\figbox}{\includegraphics{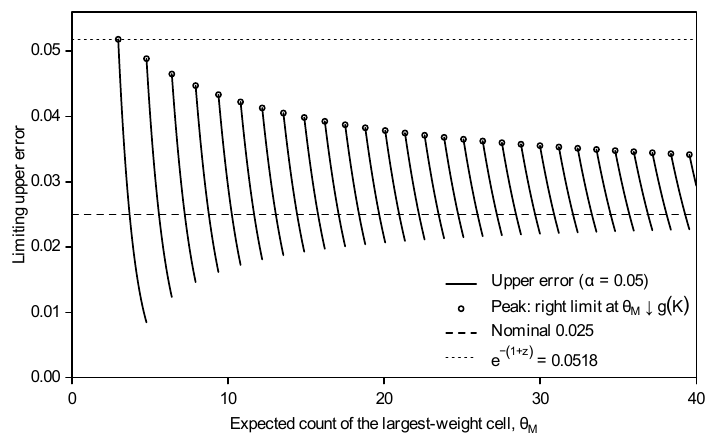}}%
\begin{minipage}[b]{\wd\figbox}\usebox{\figbox}\end{minipage}\hfill
\begin{minipage}[b]{\dimexpr\textwidth-\wd\figbox-1.5em\relax}
\caption{Limiting upper error $\FU$ of the Fay--Feuer upper limit as a function of $\thM$, the expected
count of the cell with the largest weight, in the joint limit of Theorem~\ref{thm:limit}, $\alpha=0.05$
($\wM=1$). The peaks are approached as $\thM$ decreases to the discontinuities and are not
attained. For larger $\thM$, the peaks approach $\alpha/2$ slowly, at the rate $(K+1)^{-1/2}$ of
\eqref{eq:peaks}.}\label{fig:limit}
\end{minipage}
\end{figure*}

In the joint limit $c\to\infty$ and $\tau^2=rc\to0$, with $\wM=1$, the contribution
$r\NS$ concentrates around its diverging mean $c$, so that $Y-c$ converges in distribution to
$\Pois(\thM)$. The parameters $\alpha$ and $\thM$ are held fixed, and
$r=\tau^2/c\to0$.
Let $N\sim\Pois(\thM)$ and, for non-negative integers $n$ and $K$,
\begin{equation}\label{eq:gk}
\begin{gathered}
g(n)=(n+1)+z\sqrt{n+1},\\
\mathcal G=\{g(n):n=0,1,\dots\},\\
\pi_K=\Prob\{\Pois(g(K))\le K\}.
\end{gathered}
\end{equation}
In the theorem below, $g(n)$ is the limit of $U-c$ given $\NM=n$, $\mathcal G$ is the set of
discontinuities of the limiting upper error, and $\pi_K$ is its right-hand limit at $g(K)$, the
peak of a sawtooth (Fig.~\ref{fig:limit}).

\begin{theorem}\label{thm:limit}
Fix $\alpha\in(0,1)$ and $\thM>0$. Let $(r_j,\theta_{S,j})$, $0<r_j\le1$, be a sequence of
two-weight configurations with $c_j=r_j\theta_{S,j}\to\infty$ and $\tau_j^2=r_jc_j\to0$, and let
$P_j(\thM)=\Prob(U<\mu)$.
\begin{enumerate}[(i)]
\item If $\thM\notin\mathcal G$, then $P_j(\thM)\to\FU(\thM):=\Prob\{g(N)<\thM\}$.
\item $\FU=0$ on $(0,g(0)]$, and on $(g(K),g(K+1)]$ $\FU(\thM)=\Prob_{\thM}(N\le K)$, which is
strictly decreasing in $\thM$. On each such interval, the supremum $\pi_K$ is approached as
$\thM\downarrow g(K)$ but is not attained. Hence
$\sup_{\thM>0}\FU(\thM)=\sup_{K\ge0}\pi_K$.
\item If $\pi_K>\alpha/2$ for some $K\ge0$, then some two-weight configuration
$(r,\thS,\thM)$ with $0<r<1$ satisfies $\Prob(U<\mu)>\alpha/2$, that is, the upper limit
$U$ has one-sided coverage below $1-\alpha/2$. Moreover
$\lim_{j\to\infty}\sup_{\thM>0}P_j(\thM)=\sup_{\thM>0}\FU(\thM)$.
\end{enumerate}
\end{theorem}

By Chebyshev's inequality $r\NS-c\to0$ and $r^2\NS\to0$ in probability. Given $\NM=n$, the shape of
the upper gamma distribution therefore tends to infinity while its variance tends to $n+1$, and
by Lemma~S1 and $\psip(a)\to z$, $U-c\to g(n)$. Since $\mu-c=\thM$, part (i) follows by
dominated convergence over $n$. Part (ii) follows because the Poisson distribution function decreases
in its mean, and the first statement of (iii) by taking $\thM$ slightly above $g(K)$. The limit in
(iii) follows from this lower bound and an upper bound obtained along a sequence of values of $\thM$
that nearly attain the suprema; such a sequence may tend to zero, to a finite value or to infinity
(Section~S3).

The sawtooth structure of $\FU$ (Fig.~\ref{fig:limit}) admits a direct interpretation in terms of the exact
Poisson upper limit. The peak $\pi_K$
is the probability of at most $K$ events for a Poisson mean equal to the limiting upper limit after $K$
events in the cell with the largest weight. For the exact upper limit $\uG(K)$
the same probability equals $\alpha/2$ by the duality between the Poisson and gamma distributions, so each tooth compares
$g(K)$ with $\uG(K)$: the peak exceeds $\alpha/2$ exactly when $g(K)<\uG(K)$. By the same duality, $\pi_K$
is the probability that a gamma variable with shape $K+1$ exceeds its mean by more than $z$ standard
deviations, and $g(K)$ is the normal approximation to $\uG(K)$, the $p$-quantile of the gamma
distribution with shape $K+1$.

\begin{theorem}\label{thm:peaks}
In the setting of Theorem~\ref{thm:limit}, let $\alpha\in(0,1)$.
\begin{enumerate}[(i)]
\item The first peak is $\pi_0=e^{-(1+z)}$.
\item The peaks satisfy
\begin{equation}\label{eq:peaks}
\begin{split}
\pi_K={}&\frac{\alpha}{2}+\frac{\phi(z)\,(z^2-1)}{3\sqrt{K+1}}+o\bigl(K^{-1/2}\bigr)\\
&(K\to\infty).
\end{split}
\end{equation}
\item If $\alpha\in(0,0.10]$, then $\pi_K<\pi_0$ for every $K\ge1$. Hence
$\sup_{\thM>0}\FU(\thM)=e^{-(1+z)}$, approached as $\thM\downarrow1+z$ and not attained. For
$\alpha=0.05$ the supremum is $0.051821$ to six decimal places, about $2.07$ times $\alpha/2$.
\end{enumerate}
\end{theorem}

Parts (i) and (ii) of Theorem~\ref{thm:peaks} have analytic proofs; part (iii) has a computer-assisted proof.
Part (i) follows from \eqref{eq:gk} because $g(0)=1+z$. For part (ii), $\pi_K$ is the probability that the
standardized sum of $K+1$ independent standard exponential variables exceeds $z$, and the one-term
Edgeworth expansion \citep[Section~XVI.4, Theorem~1]{feller1971introduction} gives \eqref{eq:peaks}. For
part (iii), we reduce the proof to the single level $\alpha=0.10$. A
monotonicity lemma for gamma tails (Lemma~S4) shows that, for every $K\ge1$, the ratio
$\pi_K/\pi_0$ decreases in $z\ge1$, so that the inequality at $\alpha=0.10$ implies it at every smaller
$\alpha$. At $\alpha=0.10$, the Berry--Esseen inequality for identically distributed summands
\citep[Theorem~1]{korolev2012improvement}, applied to the sum of $K+1$ independent exponential variables,
gives the inequality for $K\ge2{,}051$, and we establish rigorous upper bounds on $\pi_K/\pi_0$ for
$1\le K\le2{,}050$. Sections~S4 and~S5 give the analytic arguments and the computational verification.

The ratio of the supremum to the nominal value is 1.42, 2.07, 5.60 and 27.4 at $\alpha=0.10$, 0.05, 0.01
and 0.001. Thus the relative extent of undercoverage increases with the
confidence level. This monotonicity also holds analytically: the logarithmic derivative of
$e^{-(1+z)}/\{1-\Phi(z)\}$ in $z$ is $-1+\phi(z)/\{1-\Phi(z)\}$, which exceeds $z-1$ by Mills'
inequality \citep[Eqs.~7.8.1--7.8.2]{olver2026nist} and is therefore positive for $z>1$. By Theorems~\ref{thm:limit}(iii) and~\ref{thm:peaks}(iii), for every $\alpha\in(0,0.10]$ and every
sequence of configurations as in Theorem~\ref{thm:limit}, $\lim_j\sup_{\thM>0}P_j(\thM)=e^{-(1+z)}$; in
particular, for every $\varepsilon>0$ some finite configuration has upper error above
$e^{-(1+z)}-\varepsilon$.

\begin{corollary}\label{cor:levels}
Let $\alpha\in(0,1)$.
\begin{enumerate}[(i)]
\item If $\alpha<\alpha_1:=2\{1-\Phi(1)\}\approx0.317311$, then some two-weight configuration with $0<r<1$
gives the Fay--Feuer upper limit one-sided coverage below $1-\alpha/2$.
\item If $\alpha<\alpha_2$, where $\alpha_2\approx0.053238$ is the unique root of
$e^{-(1+z)}=\alpha$ in $(0,\alpha_1)$, then some two-weight configuration with $0<r<1$ gives the Fay--Feuer
interval two-sided coverage below $1-\alpha$.
\end{enumerate}
\end{corollary}

\looseness=-1 These thresholds provide sufficient conditions for the existence of finite
counterexamples. For part (i), $z>1$ when $\alpha<\alpha_1$, so that \eqref{eq:peaks} gives
$\pi_K>\alpha/2$ for all large $K$, and Theorem~\ref{thm:limit}(iii) applies. For part (ii), the right-hand
limit of the limiting upper error at $\thM=1+z$ is $e^{-(1+z)}$ (Theorem~\ref{thm:peaks}(i)), which exceeds
$\alpha$ when $\alpha<\alpha_2$; by Theorem~\ref{thm:limit}(i) some finite configuration has upper error,
and hence two-sided error, above $\alpha$. Proposition~\ref{prop:counter}(i) provides an explicit finite
counterexample illustrating part (ii) at $\alpha=0.05$. The uniqueness of $\alpha_2$ follows from the
convexity of $-\log\{1-\Phi(z)\}$, a consequence of the monotonicity of the normal hazard (Section~S4).

Theorem~\ref{thm:limit} also gives the limit of two-sided coverage. Let $\ell(n)=n-z\sqrt n$,
$\mathcal H=\{\ell(n):n=0,1,\dots\}$ and $F_L(\thM)=\Prob_{\thM}\{\ell(N)>\thM\}$. In the setting of
Theorem~\ref{thm:limit}, for every $\thM\notin\mathcal G\cup\mathcal H$,
\[
\Prob(L\le\mu\le U)\to1-\FU(\thM)-F_L(\thM)
\]
(Proposition~S1). As $\thM\downarrow1+z$,
the limiting two-sided coverage tends to
\begin{align*}
C_*&=\Prob\{1\le\Pois(1+z)\le\lfloor(1+z)^2\rfloor\}\\
&=1-e^{-(1+z)}-\Prob\{\Pois(1+z)\ge m_*\},\\
m_*&=\lfloor(1+z)^2\rfloor+1
\end{align*}
(Lemma~S5), which equals 0.944690 ($m_*=9$) at the 95\% level and 0.971914 ($m_*=13$) at the 99\% level.
Thus $C_*$ characterizes the limiting two-sided coverage immediately to the right of the first peak. Hence, for every $\varepsilon>0$, some finite two-weight configuration has
two-sided coverage within $\varepsilon$ of $C_*$.

\section{Why conservativeness fails}\label{sec:mechanism}

We compare the limiting \FF\ upper limit with the exact Poisson upper limit. Since $r\NS-c\to0$ in probability, after removal of the diverging
shift $c$ the problem reduces to the limiting model in which $c$ is a known constant and
inference on $\mu=c+\thM$ is inference on the Poisson mean $\thM$. The exact Garwood upper limit
for $\thM$ is then $\uG(\NM)$, whereas $U-c$ tends to $g(\NM)$ (Theorem~\ref{thm:limit}).

For large counts, the one-term Edgeworth expansion applied to the gamma distribution with shape $n+1$ that
defines $\uG(n)$ gives $\uG(n)=(n+1)+z(n+1)^{1/2}+(z^2-1)/3+o(1)$ (Lemma~S3). The limiting \FF\ upper
limit $g(n)=(n+1)+z(n+1)^{1/2}$ therefore reproduces the
normal approximation to $\uG(n)$ and omits $(z^2-1)/3$, the skewness correction in the gamma quantile,
which equals 0.947 at $\alpha=0.05$. The correction is also evident at finite counts: the difference
$\uG(n)-g(n)$ equals 0.729, 0.929 and 0.945 at $n=0$, 100 and $10^4$. For $z>1$, the limiting \FF\
upper limit therefore falls below the exact upper limit for sufficiently large $n$, and this missing
correction accounts for the excess of the peaks at large $K$ in \eqref{eq:peaks}.

For a zero count, the undercoverage follows from an elementary probability argument. In the limiting
model, an upper limit $\tilde u(\NM)$ with $\tilde u(0)<u_0$ misses every $\thM\in(\tilde u(0),u_0)$
whenever $\NM=0$, an event of probability $e^{-\thM}>\alpha/2$, so that every non-randomized upper limit
with nominal one-sided coverage needs $\tilde u(0)\ge u_0$, whereas $g(0)=1+z$. At the 95\% level,
the required value is $u_0=3.689$, whereas $g(0)=2.960$. This deficit produces the first peak in
Section~\ref{sec:asymptotic} and explains the mechanism underlying the finite counterexamples in
Section~\ref{sec:counterexample}.

Both deficits arise from the shape of the approximating gamma distribution. On the original
scale, the upper gamma distribution of \FF\ has shape $a=(y+\wM)^2/(v+\wM^2)$ and skewness exactly
$2/\sqrt a=2(v+\wM^2)^{1/2}/(y+\wM)$. With $\wM=1$ and $\NM=n$, $y-c\to n$ and $v\to n$ in probability
by the Chebyshev arguments behind Theorem~\ref{thm:limit}, while $c\to\infty$; hence $a\to\infty$ and
the skewness tends to 0 in probability. The gamma distribution that defines $\uG(n)$, with shape $n+1$
and scale 1, has skewness $2/\sqrt{n+1}$, independent of $c$. This is the lack of translation
equivariance noted in Section~\ref{sec:intro}: adding the nearly constant shift $c$ increases the shape $a$
and sends the skewness $2/\sqrt a$ to zero, whereas the exact upper limit for $\mu=c+\thM$ in the
limiting model is the translate $c+\uG(\NM)$, which keeps the skewness correction of $\uG(\NM)$.

\section{Discussion}\label{sec:discussion}

Our results show that the conservativeness of the Fay--Feuer interval is an empirical property observed in
many settings rather than a mathematical guarantee. In the joint limit, the worst-case upper error converges
to $e^{-(1+z)}$ for every $\alpha\le0.10$, and its ratio to the nominal value increases with the confidence
level. Near the first peak, limiting two-sided coverage approaches $C_*$, which is below the nominal level at the
95\% and 99\% levels.

This failure reflects a structural limitation of gamma moment matching. Because it is not equivariant under
translation, a nearly deterministic component can suppress the skewness of the approximating distribution
while leaving that of the remaining Poisson variation unchanged. The same mechanism extends beyond the
two-weight setting. If the small-weight component comprises independent weighted Poisson counts with
diverging aggregate mean and vanishing aggregate variance, its centered contribution to $y$ and its
contribution to $v$ converge to zero in probability by Chebyshev's and Markov's inequalities, respectively.
Theorem~\ref{thm:limit} and the limit of two-sided coverage therefore carry over (Remark~S1).

Particularly pronounced undercoverage can occur when the stratum with the largest weight has a small expected count
and the remaining strata contribute substantially to the mean but relatively little to the variance. In
direct standardization, such configurations may arise when the distribution of person-time across strata
differs substantially from the standard population distribution. Assessing the practical frequency of such
configurations requires information about the underlying expected counts.

Whether the limiting supremum $e^{-(1+z)}$ also provides a uniform upper bound over all finite configurations for
$0<\alpha\le0.10$ remains an open problem.

\subsection*{Declaration of the use of generative AI and AI-assisted technologies}
During the preparation of this work the author used large language models (Claude, Anthropic; ChatGPT
with GPT-6.3 Astra, OpenAI) in order to support the drafting and revision of text, the derivation and
checking of proofs, and the writing of analysis code. The author verified the mathematical arguments and ran and inspected the code that produced
every reported value. After using these tools, the author reviewed and edited the content as necessary and
takes full responsibility for the content of the publication.

\subsection*{Supplementary material}
The Supplementary Material contains the proofs of Proposition~\ref{prop:counter}, Theorems~\ref{thm:limit}
and~\ref{thm:peaks}, Corollary~\ref{cor:levels} and the limit of two-sided coverage, including the
computer-assisted proofs, and lists the scripts. The scripts and their recorded outputs are archived \citep{nonomiya2026code}. The Supplementary Material is available as an ancillary file with this article.

\bibliographystyle{apacite}
\bibliography{ffgamma}

\end{document}